\documentclass[letterpaper,11pt]{article}
\usepackage[T1]{fontenc}
\usepackage{lmodern}
\usepackage{microtype}

\usepackage[margin=1in]{geometry}
\usepackage{amsmath,amssymb,amsthm}
\usepackage{graphicx}
\usepackage{booktabs}
\usepackage{xcolor}
\usepackage{enumitem}
\usepackage{todonotes}
\usepackage{tcolorbox}
\usepackage[font=small,labelfont=bf]{caption}
\usepackage{tikz}
\usetikzlibrary{decorations.pathreplacing,positioning,shapes.geometric,arrows.meta,calc}
\usepackage{cite}

\usepackage[
    plainpages=false,
    pdfpagelabels,
    bookmarks=false,
    breaklinks=true,
    linktocpage,
    pagebackref,
    colorlinks=true,
    linkcolor=blue,
    urlcolor=blue,
    citecolor=red
]{hyperref}

\setlist{topsep=3pt,itemsep=2pt,parsep=0pt}

\newtheorem{lemma}{Lemma}
\numberwithin{lemma}{section}
\newtheorem{theorem}[lemma]{Theorem}

\newtheorem{proposition}[lemma]{Proposition}

  {\begin{proof}[#1]}{\end{proof}}
\newcommand{\restatedname}{}
\newtheorem*{restatedthm}{\restatedname}
\newenvironment{restatement}[1]%
  {\renewcommand{\restatedname}{Theorem~\ref*{#1}}\begin{restatedthm}}{\end{restatedthm}}
\theoremstyle{remark}

\newcommand{\F}{\mathcal F}

\newcommand{\sat}{\#\mathrm{SAT}}
\newcommand{\card}[1]{\lvert #1\rvert}
\newcommand{\Zp}{\mathbb{Z}_p}

\newcommand{\defn}[1]{\textcolor[RGB]{128,0,0}{\emph{#1}}}

\definecolor{inkblue}{HTML}{245A79}
\definecolor{inkred}{HTML}{944327}

\tikzset{vtx/.style={circle,draw,fill=white,inner sep=0pt,minimum size=6mm,font=\small},
         root/.style={vtx,fill=black!10,thick},
         arc/.style={-{Stealth[length=1.7mm,width=1.35mm]},line width=.62pt}}
\title{After ETH: Directed Hamiltonicity in Subexponential Time}

\author{%
  Ajaykrishnan E S\thanks{%
    Department of Computer Science,
    University of California, Santa Barbara, USA.
    Email: \href{mailto:aj66@ucsb.edu}{\nolinkurl{aj66@ucsb.edu}}.
    Web: \url{https://ajaykrishnan-es.github.io}.
  }
  \and
  Daniel Lokshtanov\thanks{%
    Department of Computer Science,
    University of California, Santa Barbara, USA.
    Email: \href{mailto:daniello@ucsb.edu}{\nolinkurl{daniello@ucsb.edu}}.
    Web: \url{https://sites.cs.ucsb.edu/~daniello}.
  }
  \and
  Saket Saurabh\thanks{%
    The Institute of Mathematical Sciences, Chennai, India;
    Department of Informatics, University of Bergen, Norway.
    Email: \href{mailto:saket@imsc.res.in}{\nolinkurl{saket@imsc.res.in}}.
    Web: \url{https://sites.google.com/view/sakethome/home}.
  }
  \and
  Jie Xue\thanks{%
    Department of Computer Science,
    New York University Shanghai, China.
    Email: \href{mailto:jiexue@nyu.edu}{\nolinkurl{jiexue@nyu.edu}}.
    Web: \url{https://jie-xue.github.io}.
  }
}
\date{}

\begin{document}

\pagenumbering{gobble}

\maketitle

\begin{abstract}

We show that {\sc Hamiltonian Cycle} and {\sc Hamiltonian Path} both have algorithms running in time $2^{O_\delta(n/\log^{1/2-\delta}n)}$ for every $\delta \in (0,\frac{1}{2})$, assuming the recent $2^{O_k(N\log\log N/\sqrt{\log N})}$ time algorithms for counting satisfying assignments of a CNF formula of width $k$ on $N$ variables.

% Our reduction has two steps.
% The first step deterministically computes $2^{O(n/\log n)}$ spanning subgraphs of the input graph, each of maximum out-degree $O(\log^4n)$, at least one of which is Hamiltonian whenever the input graph is.
% The second step encodes the Hamiltonian cycles of each such subgraph by a formula as above, whose number of satisfying assignments is divisible by $p$ if the subgraph has no Hamiltonian cycle, and is not divisible by $p$ with probability $2^{-O(n/\log n)}$ otherwise.
% This step is randomized and relies on a squarefree variant of the DeMillo--Lipton--Schwartz--Zippel lemma.
% 
\end{abstract}

\newpage
\pagenumbering{arabic}

\section{Introduction}\label{sec:intro}
% !TEX root = main.tex
% Section body for \section{Introduction}.

% \todo[inline]{need to check citations}

A \defn{Hamiltonian cycle} in a directed or undirected graph $G$ is a cycle that visits every vertex of $G$ exactly once, and a \defn{Hamiltonian path} in $G$ is a path that visits every vertex of $G$ exactly once.
In the {\sc Hamiltonian Cycle} and {\sc Hamiltonian Path} problems, we are given a graph $G$ and have to decide whether $G$ has a Hamiltonian cycle and a Hamiltonian path, respectively.
{\sc Hamiltonian Cycle}, in both its directed and its undirected version, is among Karp's original NP-complete problems~\cite{Karp72HC}.
Since then, the two problems have served as a testbed for many of the central techniques in exact and parameterized algorithms~\cite{CFKLMPPS15}, from inclusion--exclusion~\cite{Karp82} and algebraic sieves~\cite{Bjorklund14,BHKK17} to Cut\&Count~\cite{CutCount} and representative families~\cite{BCKN,FLPS}.

% On directed graphs, the hardness lies entirely in connectivity: a set of vertex-disjoint cycles covering all vertices corresponds to a perfect matching between the tails and the heads of the arcs, and can be found in polynomial time, while requiring these cycles to form a single cycle makes the problem NP-complete.

The dynamic programming algorithms of Bellman~\cite{Bellman} and of Held and Karp~\cite{HeldKarp} from 1962 solve {\sc Hamiltonian Cycle} on $n$-vertex graphs in time $O(n^22^n)$, and for decades no algorithm was known that improves on this bound by an exponential factor.
For undirected graphs, this barrier was broken by Bj\"orklund~\cite{Bjorklund14}, whose randomized algorithm runs in time $O^*(1.657^n)$, where $O^*$ hides factors polynomial in $n$, and for directed graphs it was broken only recently by the randomized $O^*(1.9133^n)$-time algorithm of Koana and Kumabe~\cite{KoanaKumabe26}.
For the weighted version, the {\sc Traveling Salesman Problem}, the bound of Bellman, Held, and Karp has been improved only in special cases; for instance, Nederlof~\cite{Nederlof20} solves it on bipartite graphs in time $o(1.9999^n)$, assuming that matrix multiplication takes quadratic time.
The counting versions of the problem have seen similar progress: the number of directed Hamiltonian cycles can be computed in time $2^{n-\Omega(\sqrt n)}$~\cite{BaitianLi26}, and their parity in time $O^*(1.619^n)$~\cite{BH13} (see also~\cite{HanqingLi26}).

Nevertheless, all of these running times are exponential in $n$, and until recently there was good reason to believe that this is unavoidable: sparse {\sc 3-SAT} reduces to {\sc Hamiltonian Cycle} with only a linear increase in size, so under the Exponential Time Hypothesis (ETH) of Impagliazzo, Paturi, and Zane, neither problem can be solved in time $2^{o(n)}$~\cite{IP01,IPZ01,CFKLMPPS15}.
This picture changed with the recent algorithms of OpenAI~\cite{OpenAIETH26} and of Anthropic~\cite{ClaudeETH26}, which count the satisfying assignments of CNF formulas of bounded width in subexponential time and thereby refute ETH.
% ; Mazor and Pass have since given an elementary proof of this refutation~\cite{MazorPass26}.

The new counting algorithms have quickly led to subexponential-time algorithms for many other problems on $n$-vertex graphs, such as counting independent sets, cliques, vertex covers, dominating sets, and proper $q$-colorings~\cite{OpenAIETH26,ClaudeETH26}, {\sc Odd Cycle Transversal} and the connected versions of {\sc Vertex Cover} and {\sc Dominating Set}~\cite{Senge26,KunduEtAl26}, and counting feedback vertex sets, induced trees, and induced paths~\cite{WuWang26}.
They also extend to directed problems such as {\sc Directed Steiner Tree} and {\sc Maximum Leaf Out-Branching}, to parameterized problems such as {\sc Cluster Editing}~\cite{KunduEtAl26,FirbasSorge26}, to counting set covers and exact hitting sets~\cite{KunduEtAl26,ChenJiangZhu26}, to {\sc Steiner Tree} and its variants~\cite{HajiaghayiMittal26}, and, on sparse instances, to counting perfect matchings, {\sc Max-Cut}, and {\sc Max-$k$-SAT}~\cite{OpenAIETH26,Bhattacharjee26}.
For Hamiltonicity, however, all known subexponential algorithms depend on the density of the graph~\cite{Tulsyan26,WuWang26,Gajulapalli26}; for instance, Hamiltonian paths and cycles can be counted in time $2^{o(n)}$ when the average degree is $2^{o(\sqrt{\log n})}$~\cite{Tulsyan26}.

It is therefore natural to ask whether {\sc Hamiltonian Cycle} and {\sc Hamiltonian Path} admit subexponential-time algorithms on arbitrary graphs.
% Note that the reduction from {\sc 3-SAT} mentioned above points in the wrong direction for this question.
% To use a counting algorithm for formulas, we instead need to encode Hamiltonian cycles by formulas whose number of variables is almost linear in the number of vertices, while an encoding with one variable per arc already uses $\Theta(n^2)$ variables on dense graphs.
We answer this question in the affirmative by giving the following theorem.

\begin{theorem}\label{cor:algorithm}
    For every fixed $\delta\in(0,1/2)$, there is a randomized algorithm with one-sided error that solves {\sc Hamiltonian Cycle} and {\sc Hamiltonian Path} on directed and undirected graphs with $n$ vertices in time $2^{O_\delta(n/\log^{1/2-\delta}n)}$.
\end{theorem}

\noindent
Here, the statements for undirected graphs and for Hamiltonian paths follow from the one for Hamiltonian cycles in digraphs by two standard reductions: an undirected graph on $n\ge3$ vertices has a Hamiltonian cycle if and only if the digraph obtained by replacing every edge by its two orientations has one, and a digraph has a Hamiltonian path if and only if the digraph obtained by adding a new vertex with arcs to and from every other vertex has a Hamiltonian cycle.

\smallskip
\begin{figure}[!htbp]
\centering
\begin{tikzpicture}[
   box/.style={draw,rounded corners=3pt,fill=black!4,align=center,font=\small,
               text width=3.1cm,minimum height=1.7cm,inner sep=4pt},
   pipe/.style={-{Stealth[length=2.2mm,width=1.7mm]},line width=.8pt,inkblue},
   lab/.style={font=\scriptsize,align=center,text width=2.7cm}]
  \node[box] (G) at (0,0) {input digraph $G$\\ on $n$ vertices};
  \node[box] (H) at (5.9,0) {$2^{O(n/s)}$ spanning\\ subgraphs $H$ of\\ outdegree $O(s^4)$};
  \node[box] (F) at (11.8,0) {$2^{O(n/s)}$ pairs $(\varphi,p)$\\ of width $O(1/\varepsilon)$ with\\ $O(ns^{\varepsilon}/\varepsilon)$ variables};
  \draw[pipe] (G) -- node[lab,above=2pt]{Theorem~\ref{thm:sparse}\\ (deterministic)}
                     node[lab,below=2pt]{$r=\lceil n/(s+2)^2\rceil$} (H);
  \draw[pipe] (H) -- node[lab,above=2pt]{Theorem~\ref{thm:subgraph}\\ (randomized)}
                     node[lab,below=2pt]{$2^{O(n/\log n)}$ trials\\ per graph} (F);
\end{tikzpicture}
\caption{The two steps of the reduction for {\sc Hamiltonian Cycle} on digraphs, where $s=\lceil\log_2(2n)\rceil$.
If $G$ is Hamiltonian, then some graph $H$ contains a Hamiltonian cycle of $G$, and with probability at least $1-\mathrm e^{-2}$ some pair $(\varphi,p)$ produced from this $H$ has $\sat(\varphi)\not\equiv0\pmod p$.
If $G$ is not Hamiltonian, then $p$ divides $\sat(\varphi)$ for every pair.}
\label{fig:pipeline}
\end{figure}
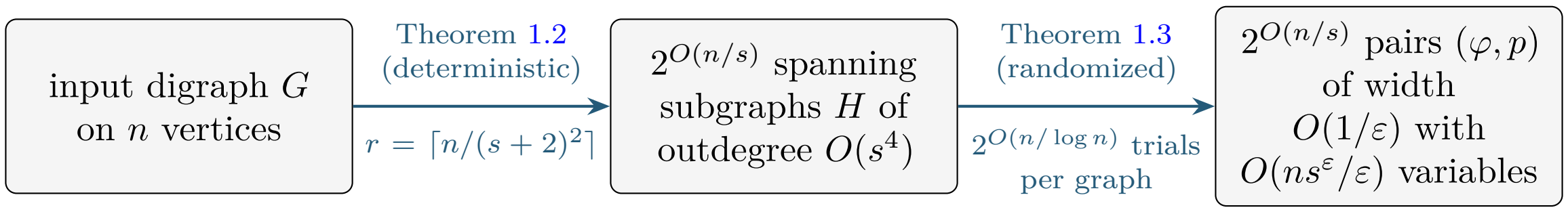

We achieve this via a randomized reduction from {\sc Hamiltonian Cycle} to counting, modulo a small prime, the satisfying assignments of few CNF formulas of bounded width with few variables.
Our reduction consists of two steps (see Figure~\ref{fig:pipeline}), the first of which makes the input graph sparse.
Sparsity is what allows an encoding with few variables, since every vertex can then choose its successor among only few candidates, and several earlier algorithms for Hamiltonicity rely on it as well, such as the $2^{n-\Omega(n/d)}$-time algorithm of Bj\"orklund and Williams for counting directed Hamiltonian cycles in graphs of average degree $d$~\cite{BjorklundWilliams19}, the detection algorithm of Senge for undirected graphs with $O(n)$ edges, which is based on bounded-width counting and isolation~\cite{Senge26}, and the deterministic $2^{O(n\log(2+d)/\sqrt{\log n})}$-time counting algorithm of Tulsyan for undirected graphs of average degree $d$~\cite{Tulsyan26}.
However, we cannot hope to replace the input graph by a single equivalent sparse graph in polynomial time, since by a result of Jansen and Pieterse, {\sc Hamiltonian Cycle} admits no compression to $O(n^{2-\eta})$ bits for any $\eta>0$, unless $\mathrm{NP}\subseteq\mathrm{coNP}/\mathrm{poly}$~\cite{JansenPieterse17}.
Instead, our first step deterministically computes a list of $2^{O(n/\log n)}$ spanning subgraphs of maximum outdegree $O(\log^4n)$, one of which contains a minimum-cost Hamiltonian cycle whenever the input graph has one; this is the special case $r=\lceil n/(s+2)^2\rceil$, with $s=\lceil\log_2(2n)\rceil$, of the following theorem.

\newcommand{\sparsethm}{
    Let $G$ be a digraph on $n\ge2$ vertices in which every arc has an integer cost given in binary, let $\ell$ be the length of this input, let $1\le r\le n$ be an integer, and let $d=36\lceil n/r\rceil^2$. 
    There is a deterministic algorithm that uses $n^{O(r)}\ell^{O(1)}$ time, polynomial space and outputs a list of at most $n^{O(r)}$
    % \todo{write better bound} 
    spanning subgraphs $H$ of $G$, with the following two properties:
    \begin{itemize}
        \item[-] All of the output graphs $H$ satisfy $\Delta^+(H)\le d$,
        % and $\Delta^-(H)\le d$,
        \item[-] If $G$ has a Hamiltonian cycle, then there exists an output graph $H$ that contains a minimum-cost Hamiltonian cycle of $G$.
    \end{itemize}
    % The same holds for minimum-cost Hamiltonian paths, with free or prescribed endpoints, and for undirected graphs, where the maximum degree of every output graph is at most $2d$.
}
\begin{theorem}\label{thm:sparse}
    \sparsethm
\end{theorem}

In the second step, we encode the Hamiltonian cycles of every graph in this list by a CNF formula of bounded width with $O(n\log^{\varepsilon}n)$ variables, whose number of satisfying assignments modulo a prime $p=O(\log n)$ detects a Hamiltonian cycle with probability $2^{-O(n/\log n)}$.
Repeating this $2^{O(n/\log n)}$ times for every graph in the list then gives Theorem~\ref{thm:reduction}, and the encoding is given by the following theorem.

\newcommand{\subgraphthm}{
    Let $c\ge0$ and $C\ge1$ be constants, let $\varepsilon\in(0,1]$ be fixed, and let $H$ be a digraph on $n\ge2$ vertices with $\Delta^+(H)\le C\log^cn$. 
    There is a randomized algorithm that runs in time polynomial in $n$ and constructs a CNF formula $\varphi$ together with a prime $p$ satisfying $\log n<p = O(\log n)$ such that:
    \begin{itemize}
        \item[-] $\varphi$ has width at most $2\lceil(c+2)/\varepsilon\rceil$, $O(n\log^{\varepsilon}n/\varepsilon)$ variables, where the constant depends only on $c$ and $C$, and length polynomial in $n$.
        \item[-] If $H$ has no Hamiltonian cycle, then $p$ divides $\sat(\varphi)$; otherwise, $p$ does not divide $\sat(\varphi)$ with probability at least $(1-1/p)^n\ge2^{-2n/\log n}$.
    \end{itemize}
}
\begin{theorem}\label{thm:subgraph}
    \subgraphthm
\end{theorem}

We now show how the two theorems combine to give the following reduction.
\begin{theorem}\label{thm:reduction}
    For every fixed $\varepsilon\in(0,1]$, there is a randomized algorithm that, given a digraph $G$ on $n\ge2$ vertices, runs in time $2^{O(n/\log n)}n^{O_\varepsilon(1)}$, polynomial space and outputs a list of $2^{O(n/\log n)}n^{O_\varepsilon(1)}$ pairs $(\varphi,p)$ where $\varphi$ is a CNF formula and $p$ is a prime, with the following properties:
    \begin{itemize}
        \item[-] $p=O(\log n)$, $\varphi$ has width at most $2\lceil6/\varepsilon\rceil$, $O(n\log^{\varepsilon}n/\varepsilon)$ variables and length polynomial in $n$,
        \item[-] If $G$ has no Hamiltonian cycle, then $p$ divides $\sat(\varphi)$ for every pair $(\varphi,p)$ in the list,
        \item[-] If $G$ has a Hamiltonian cycle, then with probability at least $2/3$, $p$ does not divide $\sat(\varphi)$ for some pair $(\varphi,p)$ in the list.
    \end{itemize}
\end{theorem}
\begin{proof}[Proof of Theorem~\ref{thm:reduction}]
    Let $s=\lceil\log_2(2n)\rceil$ and $r=\lceil n/(s+2)^2\rceil$.
    We run the algorithm of Theorem~\ref{thm:sparse} on $G$, with all arc costs equal to one, and for every output graph $H$, we run $T:=2^{1+\lceil2n/\log n\rceil}$ independent trials of the algorithm of Theorem~\ref{thm:subgraph} on $H$ with $c=4$, and outputs all the resulting pairs $(\varphi,p)$.
    % 
    % We first verify that Theorem~\ref{thm:subgraph} applies.
    Observe that since $r\ge n/(s+2)^2$ and $(s+2)^2$ is an integer, we have $\lceil n/r\rceil\le(s+2)^2$, and hence every output graph $H$ satisfies $\Delta^+(H)\le36(s+2)^4\le C\log^4n$ for a suitable constant $C$.
    Consequently, every pair $(\varphi,p)$ satisfies $p=O(\log n)$, and $\varphi$ has width at most $2\lceil6/\varepsilon\rceil$, $O(n\log^{\varepsilon}n/\varepsilon)$ variables, and length polynomial in $n$. 
    
    As $\log n<s$, we have $r\log n\le n/s+s$, so the algorithm of Theorem~\ref{thm:sparse} outputs $n^{O(r)}=2^{O(n/\log n)}$ graphs in time $2^{O(n/\log n)}n^{O(1)}$.
    Together with the $T=2^{O(n/\log n)}$ trials per graph, each of which takes time polynomial in $n$, this gives the claimed bounds on the running time and on the length of the list.
    Moreover, both algorithms run in polynomial space, and we process the output graphs one at a time, so the whole algorithm runs in polynomial space.
    Finally, we verify the last two properties.
    If $G$ has no Hamiltonian cycle, then neither does any of its subgraphs, and hence $p$ divides $\sat(\varphi)$ for every pair by Theorem~\ref{thm:subgraph}.
    If $G$ has a Hamiltonian cycle, then by Theorem~\ref{thm:sparse} some output graph $H$ contains one, and by Theorem~\ref{thm:subgraph}, each of the $T$ trials on $H$ independently produces a pair with $p\nmid\sat(\varphi)$ with probability at least $q:=2^{-2n/\log n}$.
    Since $T\ge2/q$, all of these trials fail with probability at most $(1-q)^T\le\mathrm e^{-qT}\le\mathrm e^{-2}<1/3$.
\end{proof}

The fixed-width counting algorithms of~\cite{OpenAIETH26,ClaudeETH26} count the satisfying assignments of a CNF formula of width $k$ on $N$ variables in time $2^{O_k(N\log\log N/\sqrt{\log N})}$, up to a factor polynomial in its length.
Applying them to every formula given by Theorem~\ref{thm:reduction} with $\varepsilon=\delta/2$, where the $\log\log N$ factor is absorbed by the slack $\log^{\delta/2}n$, gives our main result.

% We remark that a deterministic algorithm also follows from our first step.
% Replacing every vertex of a sparse output graph by a path on three vertices, as in the reduction of Tulsyan from directed to undirected graphs~\cite{Tulsyan26}, gives an undirected graph on $3n$ vertices of polylogarithmic average degree, and applying his exact counting algorithm to these graphs decides Hamiltonicity of the input graph deterministically in time $2^{O(n\log\log n/\sqrt{\log n})}$.
% We also expect deterministic versions of the second step and stronger sparsification to be possible, but our focus in this paper is on the simplest reduction that we could find.

The rest of the paper is organized as follows.
Section~\ref{sec:prelim} fixes our notation.
Section~\ref{sec:sparsification} proves the sparsification step, Theorem~\ref{thm:sparse}, and Section~\ref{sec:reduction} proves the encoding step, Theorem~\ref{thm:subgraph}.
Each of these sections begins with an overview of the main ideas of its proof, followed by the formal details.

% \section{Overview of the Reduction}\label{sec:techOverview}
% \input{2_Technical_Overview}

\section{Preliminaries}\label{sec:prelim}
% !TEX root = main.tex
All digraphs in this paper are finite and have neither loops nor parallel arcs, though they may contain both $(u,v)$ and $(v,u)$.
For a digraph $G$, $V(G)$ and $E(G)$ denote its vertex set and arc set.
For an arc $(u,v)$, which we also write as $u\to v$, the vertex $u$ is its \defn{tail} and $v$ is its \defn{head}.
The out-neighbors of a vertex $u$ form the set $N^+(u)$, the outdegree of $u$ is $d^+(u)=\card{N^+(u)}$, and $\Delta^+(G)$ is the maximum outdegree in $G$.
A subgraph $H$ of $G$ is \defn{spanning} if $V(H)=V(G)$, and for a set $A$ of arcs, $G-A$ is the digraph obtained from $G$ by deleting the arcs in $A$.
Paths and cycles in digraphs are directed, and since there are no loops, every cycle has at least two vertices.

A \defn{cycle cover} of $G$ is a set of vertex-disjoint directed cycles in $G$ that together contain all vertices of $G$; equivalently, it is a set of arcs in which every vertex is the tail of exactly one arc and the head of exactly one arc.
We think of a Hamiltonian cycle as its set of arcs, so the Hamiltonian cycles of $G$ are exactly its cycle covers with a single cycle.
The sets of all Hamiltonian cycles and of all cycle covers of $G$ are denoted by $\mathcal{HC}(G)$ and $\mathcal{CC}(G)$.

Our formulas are in conjunctive normal form: a \defn{CNF formula} is a conjunction of \defn{clauses}, each of which is a disjunction of \defn{literals}, that is, of Boolean variables and their negations.
The \defn{width} of a CNF formula is the maximum number of literals in one of its clauses, and its \defn{length} is the total number of literals over all clauses.
The number of satisfying assignments of a CNF formula $\varphi$ is denoted by $\sat(\varphi)$.

All logarithms are base $2$, $\mathrm e$ is the base of the natural logarithm, and $\Zp$ is the set of integers modulo an integer $p\ge2$; when $p$ is prime, $\Zp$ is a field, which we also denote by $\mathbb F_p$.
Throughout the paper, $n$ is the number of vertices of the input graph, and $s=\lceil\log(2n)\rceil$, so that $\log n<s\le\log n+2$.
A subscript in $O$-notation, as in $O_\varepsilon(\cdot)$, indicates that the hidden constant may depend on that parameter, and $O^*(\cdot)$ hides factors polynomial in $n$.
Our algorithms output their lists of graphs or formulas one element at a time, so when we say that such an algorithm runs in polynomial space, we mean its working space, which does not include the output.

\section{Sparsification to Graphs of Polylogarithmic Degree}\label{sec:sparsification}
% !TEX root = main.tex

In this section we prove Theorem~\ref{thm:sparse}, which we restate below for convenience.

\begin{restatement}{thm:sparse}
    \sparsethm
\end{restatement}

% \todo[inline]{Below can be made better : )}

\medskip
\noindent \textbf{Proof Overview:}
Our construction is inspired by \emph{representative families}, as used in dynamic programming for {\sc Hamiltonian Cycle} on graphs of bounded treewidth~\cite{BCKN,FLPS}.
In that context, a ``partial solution at a bag'' is a set of paths covering the subgraph induced by vertices in the subtree rooted at that bag, and whether it extends to a Hamiltonian cycle depends only on which of its endpoints in the bag are joined to each other.
The rest of the graph must join these endpoints in a complementary way, so that the two pairings together form a single cycle.
Instead of storing all partial solutions, it suffices to store a representative family: for every way of completing a partial solution, the family keeps one partial solution, of minimum cost, that is completed in this way. Bodlaender, Cygan, Kratsch, and Nederlof~\cite{BCKN} shows that there exists such families that are small.

In our setting, the equivalent of ``partial solutions'' is a subset of $r$ arcs of a Hamiltonian cycle, with tails $X$ and heads $Y$.
We view the $r$ paths that remain after deleting these arcs as the way of extending it, which matters only through which vertex of $Y$ each path joins to which vertex of $X$.
So for every choice of $X$ and $Y$ and every such pairing, we keep only one carefully chosen set of arcs that closes the paths into a single cycle.
The resulting family $\F$ still contains every $r$-element subset of a canonical Hamiltonian cycle, and is small.
But unlike in dynamic programming, we use $\F$ to indicate which arcs to keep. 
In particular, we guess a small set $Z$ of arcs of the canonical Hamiltonian cycle, and keep the arcs that lie in many of the sets of $\F$ that contain $Z$.

Throughout the section, $G$ is a digraph on $n\ge2$ vertices in which every arc $e$ has an integer cost $\mathrm{cost}(e)$ given in binary, and $\ell$ is the length of this input.
The \defn{cost} of an arc subset is the sum of the costs of its arcs.
The unweighted case, which is all we need in Section~\ref{sec:reduction}, is the special case in which all costs are one.
For the rest of this section, fix an integer $1\le r\le n$, and let $d:=36\lceil n/r\rceil^2$.
% Here $r$ is the number of arcs that the algorithm removes from a Hamiltonian cycle and later restores by a connector, and $d$ is the frequency threshold that decides which arcs the algorithm keeps, which also bounds the degrees of the output graphs.

For the proof of correctness of the algorithm, we need to fix a canonical Hamiltonian cycle.
To this end, we fix an arbitrarily ordering $v_1 < v_2 < \dots < v_n$ of $V(G)$.
% , which we use to break ties between solutions of equal cost.
Let $A$ be a set of arcs of $G$ in which every vertex is the tail of at most one arc.
We compare two distinct such sets $A$ and $B$ with the same set of tails in the \defn{weighted lexicographic order}, in which $A$ \defn{precedes} $B$ if either the total cost of $A$ is smaller than that of $B$, or the two costs are equal and, at the first tail $v$ (in the vertex ordering) at which $A$ and $B$ differ, the head of the arc of $A$ leaving $v$ precedes the head of the arc of $B$ leaving $v$.
Every Hamiltonian cycle of $G$ has the set of tails $V(G)$, and the head of its arc leaving a vertex $v$ is the successor of $v$ on the cycle.
If $G$ has a Hamiltonian cycle, then we refer to the first Hamiltonian cycle in the weighted lexicographic order as the \defn{canonical} Hamiltonian cycle of $G$, which we denote by $C^\star$.
When all edge costs are equal, $C^\star$ is simply the lexicographically first Hamiltonian cycle of $G$.
 
We now define the objects that the algorithm works with.
Let $X,Y\subseteq V(G)$ with $\card X=\card Y=r$.
A \defn{connector} for $(X,Y)$ is a bijection $\mu:X\to Y$ such that $(x,\mu(x))$ is an arc of $G$ for all $x\in X$.
% ; it consists of $r$ arcs of $G$ such that every vertex of $X$ is the tail of exactly one of them and every vertex of $Y$ is the head of exactly one of them.
% Conversely, every such arc subset $M$ is the arc subset corresponding to a unique connector, which we call the connector corresponding to $M$.
A \defn{routing} for $(X,Y)$ is a bijection $\rho:Y\to X$ such that $\rho(u)=u$ for every $u\in X\cap Y$.
% Intuitively, this records for every vertex of $Y$ the vertex of $X$ at which a path starting at that vertex ends, whether or not such paths exist in $G$.
For a connector $\mu$ and a routing $\rho$, the \defn{link graph} $L(\mu,\rho)$ is the undirected multigraph with vertex set $X\cup Y$ that has an edge between $x$ and $\mu(x)$ for every $x\in X$, and an edge between $y$ and $\rho(y)$ for every $y\in Y\setminus X$, and we say that $\mu$ \defn{completes} $\rho$ if $L(\mu,\rho)$ is connected.\\[-10pt]

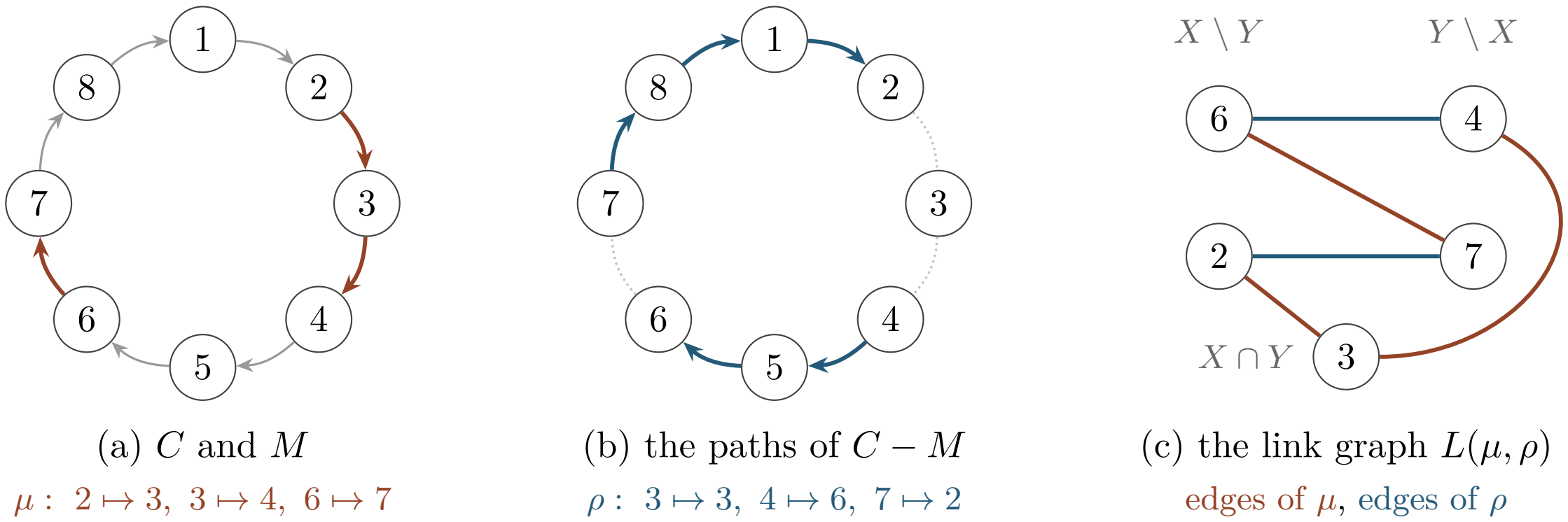
\begin{figure}[!htbp]
\centering
\begin{tikzpicture}[
    pv/.style={circle,draw=black!75,fill=white,inner sep=0pt,minimum size=6.2mm,font=\small},
    carc/.style={-{Stealth[length=1.6mm,width=1.3mm]},line width=.6pt,draw=black!40},
    marc/.style={-{Stealth[length=1.9mm,width=1.5mm]},line width=1.1pt,draw=inkred},
    parc/.style={-{Stealth[length=1.9mm,width=1.5mm]},line width=1.1pt,draw=inkblue},
    gone/.style={line width=.6pt,draw=black!25,densely dotted},
    medge/.style={line width=1.1pt,draw=inkred},
    redge/.style={line width=1.1pt,draw=inkblue},
    panellabel/.style={font=\small,align=center,anchor=north},
]
\def\R{1.55}
% (a) the cycle C with the arc set M
\begin{scope}
    \foreach \i in {1,...,8} \node[pv] (a\i) at ({90-(\i-1)*45}:\R) {$\i$};
    \foreach \i/\j in {1/2,4/5,5/6,7/8,8/1} \draw[carc] (a\i) to[bend left=20] (a\j);
    \foreach \i/\j in {2/3,3/4,6/7} \draw[marc] (a\i) to[bend left=20] (a\j);
    \node[panellabel] at (0,-\R-0.45) {(a) $C$ and $M$\\[2pt] \footnotesize\textcolor{inkred}{$\mu:\ 2\mapsto3,\ 3\mapsto4,\ 6\mapsto7$}};
\end{scope}
% (b) the paths of C - M
\begin{scope}[xshift=5.4cm]
    \foreach \i in {1,...,8} \node[pv] (b\i) at ({90-(\i-1)*45}:\R) {$\i$};
    \foreach \i/\j in {2/3,3/4,6/7} \draw[gone] (b\i) to[bend left=20] (b\j);
    \foreach \i/\j in {1/2,4/5,5/6,7/8,8/1} \draw[parc] (b\i) to[bend left=20] (b\j);
    \node[panellabel] at (0,-\R-0.45) {(b) the paths of $C-M$\\[2pt] \footnotesize\textcolor{inkblue}{$\rho:\ 3\mapsto3,\ 4\mapsto6,\ 7\mapsto2$}};
\end{scope}
% (c) the link graph L(mu, rho)
\begin{scope}[xshift=10.8cm]
    \node[font=\footnotesize,text=black!60] at (-1.2,\R+0.05) {$X\setminus Y$};
    \node[font=\footnotesize,text=black!60] at (1.2,\R+0.05) {$Y\setminus X$};
    \node[pv] (c6) at (-1.2,0.8) {$6$};
    \node[pv] (c2) at (-1.2,-0.5) {$2$};
    \node[pv] (c4) at (1.2,0.8) {$4$};
    \node[pv] (c7) at (1.2,-0.5) {$7$};
    \node[pv] (c3) at (0,-1.45) {$3$};
    \node[font=\footnotesize,text=black!60,anchor=east] at (-0.35,-1.45) {$X\cap Y$};
    \draw[redge] (c4) -- (c6);
    \draw[medge] (c6) -- (c7);
    \draw[redge] (c7) -- (c2);
    \draw[medge] (c2) -- (c3);
    \draw[medge] (c3) to[out=0,in=-30,looseness=1.5] (c4);
    \node[panellabel] at (0,-\R-0.45) {(c) the link graph $L(\mu,\rho)$\\[2pt] \footnotesize\textcolor{inkred}{edges of $\mu$}, \textcolor{inkblue}{edges of $\rho$}};
\end{scope}
\end{tikzpicture}
\caption{A Hamiltonian cycle $C$ with arcs $M$ (red) corresponding to the connector $\mu$, the paths of $C-M$ (blue) corresponding to the router $\rho$, and the resulting link graph, which is connected.}
\label{fig:routing}
\end{figure}

% Note that $X$ and $Y$ may intersect, in which case a vertex of $X\cap Y$ is the tail of one arc of $M$ and the head of another.

The motivation behind these definitions is the following.
Let $C$ be a Hamiltonian cycle of $G$, and let $M\subseteq E(C)$ be a set of $r$ arcs of $C$ whose tails form $X$ and whose heads form $Y$.
Removing $M$ from $C$ leaves $r$ vertex-disjoint paths, each starting at a vertex of $Y$ and ending at a vertex of $X$; a vertex of $X\cap Y$ loses both of its arcs on $C$ and forms a path on its own.
Mapping the first vertex of every path to its last vertex gives a routing, which we call the routing \defn{corresponding} to $C$ and $M$.
% ; it maps every vertex of $X\cap Y$ to itself, as required.
Similarly, for any set $M$ of $r$ arcs of $G$ in which every vertex is the tail of at most one arc and the head of at most one arc, and whose tails form $X$ and heads form $Y$, mapping the tail of every arc of $M$ to its head gives a connector, which we call the connector \defn{corresponding} to $M$; conversely, for a connector $\mu$ we call the set of arcs $\{(x,\mu(x)):x\in X\}$ the arc subset corresponding to $\mu$. The lemma below follows immediately from definitions.

\begin{lemma}\label{lem:cycles}
    Let $C$ be a Hamiltonian cycle of $G$, let $M\subseteq E(C)$ be the arc subset corresponding to a connector $\mu$ for $(X,Y)$, and let $\rho$ be the corresponding routing.
    If $\nu$ is a connector for $(X,Y)$, and $N$ is the arc subset corresponding to $\nu$, then $\nu$ completes $\rho$ if and only if $(E(C)\setminus M)\cup N$ is a Hamiltonian cycle of $G$.
    In particular, $\mu$ completes $\rho$.
\end{lemma}
\begin{proof}
    Let $C_N:=(E(C)\setminus M)\cup N$.
    Every vertex has exactly one outgoing and one incoming arc in $C_N$, since $N$ restores exactly the outgoing arcs at $X$ and the incoming arcs at $Y$ that were removed with $M$.
    So $C_N$ is a disjoint union of directed cycles covering $V(G)$.
    Now, $C_N$ is obtained from the link graph $L(\nu,\rho)$ by orienting every edge between $x$ and $\nu(x)$ as the arc $(x,\nu(x))$ of $N$, and replacing every edge between $y$ and $\rho(y)$, for $y\in Y\setminus X$, by the path of $E(C)\setminus M$ from $y$ to $\rho(y)$; the paths consisting of a single vertex of $X\cap Y$ need no replacement.
    Since every vertex of $G$ lies on exactly one of these paths, the cycles of $C_N$ correspond to the connected components of $L(\nu,\rho)$.
    In particular, $C_N$ is a single cycle, that is, a Hamiltonian cycle, if and only if $L(\nu,\rho)$ is connected, that is, if and only if $\nu$ completes $\rho$.
    The last claim follows since $C_M=C$.
\end{proof}

% The reason why this works is the following.
% Every $r$-element subset of $E(C^\star)$ belongs to $\F$ (Lemma~\ref{lem:canonical}), while $\F$ itself is small, namely $\card\F\le d^r$ (Lemma~\ref{lem:rank}).
% Since every member of $\F_Z$ is the arc subset corresponding to a connector, and hence has at most one arc leaving and at most one arc entering every vertex, a frequent arc is cheap to keep: every vertex is incident to at most $2d$ of them.
% A rare arc, on the other hand, is cheap to guess: if an arc of $C^\star$ does not occur in $H_Z$, then adding it to $Z$ shrinks $\F_Z$ by a factor larger than $d$.
% Since $\card\F\le d^r$, after fewer than $r$ such guesses every arc of $C^\star$ is frequent.

% \subsection{The canonical Hamiltonian cycle survives}\label{sec:canonical}

We are now ready to describe the algorithm.

\begin{tcolorbox}[colback=gray!5!white,colframe=gray!75!black]
    \textsc{Sparsification Algorithm}
    \vspace{0.1cm}
    \begin{enumerate}[leftmargin=1.5em]
        \item The algorithm tries every pair $X,Y\subseteq V(G)$ with $\card X=\card Y=r$, which we think of as the sets of tails and heads of $r$ arcs removed from a Hamiltonian cycle.
        \item For every such pair and every routing $\rho$ for $(X,Y)$ that is completed by some connector, the algorithm finds, by brute force, the first connector for $(X,Y)$ in the weighted lexicographic order that completes $\rho$.
        The arc subsets corresponding to these connectors form a family $\F_{X,Y}$, and we let $\F:=\bigcup_{X,Y}\F_{X,Y}$.
        \item For every set $Z$ of fewer than $r$ arcs of $G$, the algorithm forms the family $\F_Z:=\{M\in\F:Z\subseteq M\}$ of members of $\F$ that contain $Z$.
        \item For every such $Z$ with $\F_Z\neq\emptyset$, the algorithm outputs the spanning subgraph $H_Z$ of $G$ whose arcs are the arcs that belong to at least $\card{\F_Z}/d$ members of $\F_Z$.
    \end{enumerate}
\end{tcolorbox}

\subsection{Proof of Theorem~\ref{thm:sparse}}\label{sec:frequent}

% We are now ready to prove Theorem~\ref{thm:sparse}.
Recall that the output graph $H_Z$ consists of the arcs $a$ that belong to at least $\card{\F_Z}/d$ members of $\F_Z$, that is, the arcs $a$ with $\card{\F_{Z\cup\{a\}}}\ge\card{\F_Z}/d$. We begin by proving the properties of the output graphs.

\begin{lemma}\label{lem:degree}
    Every output graph $H_Z$ satisfies $\Delta^+(H_Z)\le d$.
\end{lemma}
\begin{proof}
    Fix a vertex $u$, and let $k$ be the number of arcs of $H_Z$ leaving $u$.
    Every member of $\F_Z$ is the arc subset corresponding to a connector, so it contains at most one arc leaving $u$.
    Hence the sizes $\card{\F_{Z\cup\{a\}}}$ over all arcs $a$ leaving $u$ sum to at most $\card{\F_Z}$.
    Since every arc $a$ of $H_Z$ has $\card{\F_{Z\cup\{a\}}}\ge\card{\F_Z}/d$, we get $k\cdot\card{\F_Z}/d\le\card{\F_Z}$.
    As the algorithm outputs $H_Z$ only when $\F_Z$ is nonempty, we conclude that $k\le d$.
\end{proof}

To show the second property, we need two lemmas about the family $\F$.
The first one shows that $\F$ contains every $r$-element subset of the canonical Hamiltonian cycle.

\begin{lemma}\label{lem:canonical}
    If $G$ has a Hamiltonian cycle, then every $r$-element subset of $E(C^\star)$ belongs to $\F$.
\end{lemma}
\begin{proof}
    Let $M\subseteq E(C^\star)$ with $\card M=r$, let $X$ and $Y$ be the sets of tails and heads of $M$, and let $\mu$ be the connector for $(X,Y)$ corresponding to $M$.
    Let $\rho$ be the routing corresponding to $C^\star$ and $M$, which is completed by $\mu$ by Lemma~\ref{lem:cycles}.
    Suppose for contradiction that a connector $\nu$ for $(X,Y)$ that precedes $\mu$ also completes $\rho$, and let $N$ be its set of arcs, so that $C':=(E(C^\star)\setminus M)\cup N$ is a Hamiltonian cycle of $G$ by Lemma~\ref{lem:cycles}.
    If $N$ has smaller cost than $M$, then $C'$ has smaller cost than $C^\star$.
    Otherwise, $N$ and $M$ have the same cost, and at the first vertex $x\in X$ at which they differ, the head of the arc of $N$ leaving $x$ precedes the head of the arc of $M$ leaving $x$.
    Then $C'$ and $C^\star$ have the same cost, and since they have the same successors outside $X$, the vertex $x$ is also the first vertex at which their successors differ, so $C'$ precedes $C^\star$.
    Both cases contradict the choice of $C^\star$.
    Hence $\mu$ is the first connector that completes $\rho$, and so $M\in\F_{X,Y}\subseteq\F$.
\end{proof}

The second one shows that $\F$ is small, and for it we need the following definition.
Let $X,Y\subseteq V(G)$ with $\card X=\card Y=r$.
Take one out-copy $x_{\rm out}$ of every vertex $x\in X$ and one in-copy $y_{\rm in}$ of every vertex $y\in Y$, which gives $2r$ copies in total.
The \defn{matchings connectivity matrix} $K_{X,Y}$ is the matrix over $\mathbb F_2$ whose rows and columns are indexed by the perfect matchings of the complete graph on these $2r$ copies, and whose entry at $(P,Q)$ is $1$ if the union of $P$ and $Q$ is connected, and $0$ otherwise.
We need the following theorem by Cygan, Kratsch, and Nederlof~\cite[Corollary~3.5]{CyganKN18}.

\begin{proposition}\label{prop:ckn}
    For all $X,Y\subseteq V(G)$ with $\card X=\card Y=r$, rank of $K_{X,Y}$ is $2^{r-1}$ over $\mathbb F_2$.
\end{proposition}

\begin{lemma}\label{lem:rank}
    % For all $X,Y\subseteq V(G)$ with $\card X=\card Y=r$, we have $\card{\F_{X,Y}}\le2^{r-1}$.
    % Consequently, 
    $\card\F\le\binom nr^22^{r-1}\le d^r$.
\end{lemma}
\begin{proof}
    Let $X,Y\subseteq V(G)$ with $\card X=\card Y=r$.
    Every routing $\rho$ gives the perfect matching $\{y_{\rm in}\,\rho(y)_{\rm out}:y\in Y\}$, and every connector $\mu$ gives the perfect matching $\{x_{\rm out}\,\mu(x)_{\rm in}:x\in X\}$.
    The union of these two matchings is connected if and only if $\mu$ completes $\rho$.
    Indeed, since $\rho(u)=u$ for every $u\in X\cap Y$, contracting the edge $u_{\rm in}u_{\rm out}$ for every such $u$ turns the union into the link graph $L(\mu,\rho)$, and contracting edges preserves connectivity.
    Hence the matrix with one row for every routing and one column for every connector, whose entry at $(\rho,\mu)$ is $1$ if $\mu$ completes $\rho$ and $0$ otherwise, is a submatrix of $K_{X,Y}$, and so its rank is at most $2^{r-1}$ by Proposition~\ref{prop:ckn}.

    Now let $\mu_1,\ldots,\mu_k$ be the connectors corresponding to the members of $\F_{X,Y}$, listed in the weighted lexicographic order, and for every $i$ choose a routing $\rho_i$ such that $\mu_i$ is the first connector that completes $\rho_i$.
    Then the entry at $(\rho_i,\mu_i)$ is $1$, since $\mu_i$ completes $\rho_i$, and the entry at $(\rho_i,\mu_j)$ is $0$ for $j<i$, since $\mu_j$ precedes $\mu_i$.
    Hence the columns $\mu_1,\ldots,\mu_k$ are linearly independent,
    % : in any nonempty sum of them, the row $\rho_i$, where $i$ is the largest index in the sum, has entry $1$.
    and since the rank of a matrix is the maximum number of its linearly independent columns, we get $|\F_{X,Y}| = k\le 2^{r-1}$.
    Finally, there are $\binom nr^2$ choices of $X$ and $Y$ which implies,
    \[
        \card\F
        \ \ \le\ \ \binom nr^2 2^{r-1}
        \ \ \le\ \ ((\mathrm en/r)^r)^2\cdot 2^{r-1}
        \ \ <\ \ \bigl(2\mathrm e^2(n/r)^2\bigr)^r
        \ \ <\ \ \bigl(36\lceil n/r\rceil^2\bigr)^r
        \ \ =\ \ d^r.
        \qedhere
    \]
\end{proof}

We can now prove the second property of the output subgraphs.

\begin{lemma}\label{lem:hamiltonian}
    If $G$ has a Hamiltonian cycle, then some output graph $H_Z$ contains every arc of $C^\star$.
\end{lemma}
\begin{proof}
    For every $Z\subseteq E(C^\star)$ with $\card Z\le r$, the family $\F_Z$ is nonempty, since $Z$ is contained in an $r$-element subset of $E(C^\star)$, which belongs to $\F$ by Lemma~\ref{lem:canonical}.
    Start with $Z=\emptyset$.
    As long as some arc $a$ of $C^\star$ is missing from $H_Z$, replace $Z$ by $Z\cup\{a\}$.
    Note that $a\notin Z$, since every arc of $Z$ occurs in all members of $\F_Z$ and hence belongs to $H_Z$.
    Moreover, since $a$ is missing from $H_Z$, we have $\card{\F_{Z\cup\{a\}}}<\card{\F_Z}/d$.
    So by a straightforward induction, after $j$ such steps we have $\card{\F_Z}<\card\F/d^j$.
    If the process reached $\card Z=r$, then by Lemma~\ref{lem:rank} we would have $\card{\F_Z}<\card\F/d^r\le1$, contradicting the non-emptiness of $\F_Z$.
    Hence the process stops at some $Z\subseteq E(C^\star)$ with $\card Z<r$ and $E(C^\star)\subseteq E(H_Z)$.
    Since $\F_Z$ is nonempty, the algorithm outputs $H_Z$.
\end{proof}

Now we are ready to prove the main theorem of the section.

\begin{proof}[Proof of Theorem~\ref{thm:sparse}]
    We consider the algorithm described above. Since it is clear that the two properties of the output graphs follow from the lemmas above, what remains is to analyze the running time, the space, and the number of output graphs.
    
    % \todo[inline]{Need to read this tomorrow when less sleepy}
    
    To keep the space polynomial, we never store $\F$, but recompute its members whenever we need them.
    This is possible because membership in $\F$ is easy to test: the arc subset corresponding to a connector $\mu$ for $(X,Y)$ belongs to $\F_{X,Y}$ exactly when some routing for $(X,Y)$ is completed by $\mu$ but by no connector preceding $\mu$.
    To test this, we go through the at most $r!$ routings and, for each of them, through the at most $r!$ connectors.
    Checking whether a connector completes a routing takes polynomial time, and comparing two connectors takes time polynomial in $\ell$, since it only involves adding and comparing $r$ costs, so the test takes time $(r!)^2\ell^{O(1)}$ and polynomial space.
    Running it for each of the at most $\binom nr^2\le n^{2r}$ pairs $X,Y$ and each of their at most $r!$ connectors lists every member of $\F$ exactly once, as an arc subset determines $X$, $Y$, and its connector, and this takes time $n^{2r}(r!)^3\ell^{O(1)}=n^{O(r)}\ell^{O(1)}$ and polynomial space in total.

    Since $G$ has fewer than $n^2$ arcs, there are at most $n^{2r}$ sets $Z$ of fewer than $r$ arcs.
    For each of them, we run this enumeration once, maintaining $\card{\F_Z}$ and the sizes $\card{\F_{Z\cup\{a\}}}$ for all arcs $a$ of $G$ in counters, and afterwards we output $H_Z$ if $\F_Z\neq\emptyset$.
    Since $\card\F\le d^r$ by Lemma~\ref{lem:rank} and $d\le36n^2$, each of these fewer than $n^2+1$ counters has $O(r\log n)$ bits, so this takes polynomial space.
    Hence the algorithm runs in time $n^{2r}\cdot n^{O(r)}\ell^{O(1)}=n^{O(r)}\ell^{O(1)}$ and polynomial space, and outputs at most $n^{2r}$ graphs.
    % 
    % We remark that the algorithm can also be implemented in polynomial space, at the cost of recomputing $\F$ on the fly.
    % Indeed, the arc subset $M$ corresponding to a connector for $(X,Y)$ belongs to $\F$ if and only if there is a routing $\rho$ for $(X,Y)$ that the connector corresponding to $M$ completes and that no connector preceding it completes, which can be tested in time $(r!)^2\ell^{O(1)}$ and polynomial space.
    % So we can enumerate the members of $\F$, each exactly once, in time $n^{O(r)}\ell^{O(1)}$ and polynomial space.
    % For every set $Z$ of fewer than $r$ arcs of $G$, we run this enumeration once, maintaining $\card{\F_Z}$ and the sizes $\card{\F_{Z\cup\{a\}}}$ in counters of $O(r\log n)$ bits each, and output $H_Z$ if $\F_Z\neq\emptyset$.
    % There are at most $n^{2r}$ such sets $Z$, so the total running time is still $n^{O(r)}\ell^{O(1)}$.
\end{proof}

% We conclude this section by noting that in the rest of the paper we use $r:=\lceil n/(s+2)^2\rceil$, where $s:=\lceil\log_2(2n)\rceil$; note that $\log n<s\le\log n+2$.

\section{Solving \textsc{Hamiltonian Cycle} on Graph of Polylogarithmic Degree}\label{sec:reduction}
% !TEX root = main.tex

In this section we prove Theorem~\ref{thm:subgraph}, which we restate below for convience.

\begin{restatement}{thm:subgraph}
    \subgraphthm
\end{restatement}

For the rest of this section let us fix constants $c\ge0$ and $C\ge1$, a number $\varepsilon\in(0,1]$, and a digraph $H$ on $n\ge2$ vertices with maximum outdegree at most $C\log^cn$.
Recall that $s=\lceil\log(2n)\rceil$, so that $\log n<s\le\log n+2\le3\log n$.
By Theorem~\ref{thm:sparse} with $r=\lceil n/(s+2)^2\rceil$, every graph produced by the sparsification step has maximum outdegree at most $36\lceil n/r\rceil^2\le36(s+2)^4=O(\log^4n)$, so it satisfies this assumption with $c=4$ and a suitable constant $C$.

\medskip
\noindent \textbf{Proof Overview:}
To prove Theorem~\ref{thm:subgraph}, we construct in polynomial time a CNF formula $\varphi$ of width $O(1/\varepsilon)$ with $O(ns^{\varepsilon}/\varepsilon)$ variables, and a prime $p < 2s$.
This pair has the property that if $H$ has no Hamiltonian cycle, then $p$ divides $\sat(\varphi)$; otherwise, $p$ does not divide $\sat(\varphi)$ with probability $2^{-O(n/s)}$.

Since each clause of a bounded-width formula involves only a few variables, it is convenient to work with constraints that are local, so $\varphi$ counts cycle covers of $H$, which, unlike Hamiltonian cycles, can be described by constraints between pairs of vertices.
To filter out the cycle covers with more than one cycle, we follow the Cut\&Count technique~\cite{CutCount}: every vertex $u$ chooses a color $\kappa(u)\in\Zp$, subject to $\kappa(u)=\kappa(v)$ for every arc $u\to v$ of the cycle cover, and $\kappa(r_\star)=0$ for a fixed $r_\star\in V(H)$.
A cycle cover with $c$ cycles then has exactly $p^{c-1}$ colorings, so modulo $p$ only the Hamiltonian cycles survive in the final count.
To avoid failing whenever the number of Hamiltonian cycles is a multiple of $p$, we replace every arc $e$ by $w_e$ parallel copies, where $w_e$ is drawn uniformly at random from $\{0,\ldots,p-1\}$.
Altogether, a satisfying assignment of $\varphi$ encodes a choice, at every vertex, of one copy of an outgoing arc and of a color.
The chosen arcs must have distinct heads, so that they form a cycle cover, and the colors must satisfy the constraints above.
 
We use the above constraints to show that $\sat(\varphi)\equiv\sum_{C\in\mathcal{HC}(H)}\prod_{e\in C}w_e\pmod p$ (Lemma~\ref{lem:count}).
Now, if $H$ has a Hamiltonian cycle, then the right-hand side is a nonzero polynomial in the $w_e$ variables, and each such variable appears in it with exponent at most one, since a Hamiltonian cycle uses every arc at most once.
For such polynomials, a careful application of a squarefree variant of the DeMillo--Lipton--Schwartz--Zippel lemma~\cite{DeMilloL78,Schwartz80,Zippel79} shows that its value at our choice of $w_e$ values is nonzero modulo $p$ with probability at least $(1-1/p)^n=2^{-O(n/s)}$ (Lemma~\ref{lem:survive}).
% 
% The same lemma is used in the algebraic Hamiltonicity algorithms of Bj\"orklund~\cite{Bjorklund14} and of Bj\"orklund, Husfeldt, Kaski, and Koivisto~\cite{BHKK17}.
% 
Since $p<2s$ and every vertex has outdegree $O(\log^cn)$, every vertex has $O(s^{c+2})$ possible choices of an arc, a copy, and a color.
To encode these choices efficiently, we write each of them as a string of $O(1/\varepsilon)$ digits in base $O(s^{\varepsilon})$, and we represent each digit by one variable per possible value, exactly one of which is true.
Then every vertex needs only $O(s^{\varepsilon}/\varepsilon)$ variables to describe its choice.
Furthermore, a choice at a vertex is determined by one literal per digit, so a forbidden pair of choices at two vertices can be excluded by a single clause of width $O(1/\varepsilon)$ (Lemma~\ref{lem:encoding}), which concludes our overview.

\subsection{Reducing the problem to counting ``valid'' choice of labels modulo a prime}\label{sec:count}

We begin by picking a prime number $p$ with $s<p\le2s$, which exists by Bertrand's postulate~\cite[Theorem~418]{HardyWright}.
Now, for every arc $e$ of $H$ we draw its \defn{multiplicity}, that is, the number of copies of $e$ denoted as $w_e$, uniformly at random from $\{0,\ldots,p-1\}$, independently for different arcs.
For the remainder of this section, fix $p$ as above, and fix a vertex $r_\star$ in $V(H)$.
A \defn{label} at a vertex $u$ is a triple $(v,j,\kappa)$, where
\begin{itemize}[label = --, leftmargin = 2em]
    \item $v$ is an out-neighbor of $u$ in $H$,
    \item $j\in\{1,\ldots,w_{u\to v}\}$ is a copy of the arc $u\to v$, and
    \item $\kappa\in\Zp$ is a color, satisfying $\kappa=0$ if $u=r_\star$.
\end{itemize}
In particular, an out-neighbor $v$ of $u$ with $w_{u\to v}=0$ appears in no label at $u$.
The number of labels at $u$ is
\[
   p\cdot \sum_{v\in N^+(u)}w_{u\to v} \ \ \le\ \ p\cdot d^+(u)\cdot (p-1) \ \ <\ \ 2s\cdot C\log^cn\cdot 2s \ \ \le\ \ 4Cs^{c+2}.
\]

A \defn{valid choice} of labels is an assignment of labels to vertices of $H$ that satisfies the following two conditions, where $(x,j,\kappa)$ and $(x',j',\kappa')$ denote the labels of $u$ and $v$, respectively.
\begin{enumerate}[label=\textup{(C\arabic*)}, leftmargin = 3em]
    \item\label{c:heads} For every pair of distinct vertices $u,v\in V(H)$, we have $x\neq x'$.
    \item\label{c:colors} For every arc $u\to v$ of $H$, if $x=v$, then $\kappa=\kappa'$.
\end{enumerate}
In words, the labels of distinct vertices have distinct first entries, and if the label of $u$ has first entry $v$, then the labels of $u$ and $v$ have the same color.
% 
% We remark that each of these conditions only forbids certain pairs of labels at two distinct vertices.
% This is what allows us to encode them by a CNF formula of small width in Section~\ref{sec:cnf}.
% 
We now show that, modulo $p$, the number of valid choices is related to the number of Hamiltonian cycles of $H$, in the following manner.

\begin{lemma}\label{lem:count}
    The number of valid choices equals
    \begin{equation}\label{eq:sum}
       \sum_{D\in\mathcal{CC}(H)}p^{c(D)-1}\prod_{e\in D}w_e
       \ \ \equiv\ \ \sum_{C\in\mathcal{HC}(H)}\;\prod_{e\in C}w_e\pmod p ,
    \end{equation}
    where $c(D)$ denotes the number of cycles of~$D$.
\end{lemma}
\begin{proof}
    For a choice of labels, write $(x_u,j_u,\kappa_u)$ for the label of each vertex $u$, and let $D:=\{u\to x_u:u\in V(H)\}$ be the set of arcs given by the first entries.
    Every vertex has exactly one outgoing arc in $D$, so $\card D=n$, and by~\ref{c:heads} every vertex has at most one incoming arc in $D$.
    Since $\card D=n$, every vertex then has exactly one incoming arc in $D$, and hence $D\in\mathcal{CC}(H)$.
    Conversely, every $D\in\mathcal{CC}(H)$ corresponds to exactly one choice of first entries, namely the one in which $x_u$ is the head of the arc of $D$ leaving $u$.
    Hence it suffices to show that, for a fixed $D\in\mathcal{CC}(H)$, there are exactly $p^{c(D)-1}\prod_{e\in D}w_e$ valid choices whose first entries give $D$.
    
    Now, fix $D\in\mathcal{CC}(H)$, and observe that~\ref{c:heads} holds automatically for every choice of labels whose first entries give $D$.
    The entries $j_u$ and $\kappa_u$ of such a choice can be chosen independently, and each $j_u$ ranges over $\{1,\ldots,w_{u\to x_u}\}$, which gives $\prod_{e\in D}w_e$ choices of copies.
    For the colors, \ref{c:colors} requires $\kappa_u=\kappa_v$ for every arc $u\to v$ in $D$.
    So the colors must be constant on every cycle of $D$, and the definition of a label additionally requires $\kappa_{r_\star}=0$, which gives exactly $p^{c(D)-1}$ such colorings.
    This proves the equality in~\eqref{eq:sum}.
    For the congruence, every $D$ with $c(D)\ge2$ contributes a multiple of $p$, and the cycle covers with $c(D)=1$ are exactly the Hamiltonian cycles of $H$.
\end{proof}

\subsection{Analyzing the probability of success when $H$ is Hamiltonian}\label{sec:survive}

We recall a squarefree variant of the DeMillo--Lipton--Schwartz--Zippel lemma~\cite{DeMilloL78,Schwartz80,Zippel79}.
A polynomial is \defn{squarefree} if every variable appears with exponent at most one in each of its monomials.

\begin{proposition}\label{prop:zippel}
    Let $f$ be a nonzero squarefree polynomial of degree at most $d$ over a finite field $\mathbb F$.
    If the variables of $f$ are assigned independent values, each uniformly distributed on $\mathbb F$, then $f$ evaluates to a nonzero value with probability at least $\bigl(1-1/\card{\mathbb F}\bigr)^d$.
\end{proposition}

% Unlike the usual bound of $1-d/\card{\mathbb F}$, which cannot be used when $\card{\mathbb F}\le d$, this bound is meaningful even when $\mathbb F$ is much smaller than the degree, as in our application where $\card{\mathbb F}=p=O(\log n)$ and $d=n$.
% 
We remark that this lemma has seen applications in algorithm design before. For example, Bj\"orklund, Husfeldt, and Kaski~\cite{BHK22} state this lemma in exactly this form and apply it to a polynomial in the arc weights of a digraph, and Vassilevska Williams, Wang, Williams, and Yu~\cite{VWWY15} use it to detect subgraphs whose number may vanish modulo a given integer.

Now, by Lemma~\ref{lem:count}, the number of valid choices is congruent modulo $p$ to the polynomial over the field $\Zp$ in the variables $x_e$, one for each arc $e$ of $H$
\[
   P \ \ := \ \ \sum_{C\in\mathcal{HC}(H)}\prod_{e\in C}x_e
\]
evaluated at our choice of values $x_e = w_e$, where each $w_e$ is picked uniformly at random from $\{0,\dots,p-1\}$.
We now apply Proposition~\ref{prop:zippel} to this polynomial.

\begin{lemma}\label{lem:survive}
    If $H$ has a Hamiltonian cycle, then
    \[
       \Pr\Bigl[\,\sum_{C\in\mathcal{HC}(H)}\;\prod_{e\in C}w_e\not\equiv0\pmod p\Bigr]
       \ \ \ge\ \ (1-1/p)^n
       \ \ \ge\ \ 2^{-2n/s}.
    \]
\end{lemma}
\begin{proof}
    Observe that every monomial of $P$ is of the form $\prod_{e\in C}x_e$ for some $C\in\mathcal{HC}(H)$.
    Since a Hamiltonian cycle uses every arc at most once, $P$ is squarefree, and since every Hamiltonian cycle has exactly $n$ arcs, $P$ has degree $n$.
    Moreover, if $H$ has a Hamiltonian cycle then $P$ is not the zero polynomial: distinct Hamiltonian cycles give distinct monomials, each with coefficient $1$.
    Finally, since each $w_e$ is drawn independently and uniformly from $\{0,\ldots,p-1\}$, that is, from the field $\Zp$, the first inequality follows from Proposition~\ref{prop:zippel} with $d=n$ and $\mathbb F=\Zp$.
    For the second inequality, note that $1-x\ge2^{-2x}$ for every $0\le x\le1/2$.
    Applying this with $x=1/p\le1/2$ and using $p>s$, we obtain
    \[
        (1-1/p)^n
        \ \ \ge\ \ 2^{-2n/p}
        \ \ \ge\ \ 2^{-2n/s}.
        \qedhere
    \]
\end{proof}

\subsection{Bounded width CNF formulas that encode valid choices of labels.}\label{sec:cnf}

Let $k:=\lceil(c+2)/\varepsilon\rceil$ and $D:=4Cs^{c+2}$, so that every vertex has fewer than $D$ labels by the bound in Section~\ref{sec:count}.
Let $b:=\lceil D^{1/k}\rceil$, and note that $b\ge2$ since $D>1$, and that $b^k\ge D$.
If some vertex has no labels, then there is no valid choice, and we let $\varphi$ be the unsatisfiable formula $(x)\land(\neg x)$.
Otherwise, we arbitrarily number the labels at every vertex starting from $0$, and write each number with exactly $k$ digits in base $b$.
The resulting tuple $(t_1,\ldots,t_k)\in\{0,\ldots,b-1\}^k$ of digits, with $t_1$ the most significant one, is the \defn{digit string} of the label.
% Since $b^k\ge D$ is at least the number of labels at every vertex, the labels at a vertex each have distinct digit strings, with some tuples in $\{0,\ldots,b-1\}^k$ not corresponding to any label at that vertex.

The formula $\varphi$ has the following variables, for every vertex $v$ and every $i\in\{1,\ldots,k\}$. \defn{Indicator variables}: $\{y_{v,i,j} : 0 \leq j < b\}$, where $y_{v,i,t}$ expresses that the $i$th digit of the label at $v$ is $t$, and a set $\{z_{v,i,j} : 0 \leq j < b\}$ of \defn{auxiliary variables}. The formula $\varphi$ consists of the following four types of clauses.
\begin{enumerate}[label=\textup{(\alph*)}, leftmargin = 2em]
    \item\label{enc:amo} \emph{At most one value per digit:} $(\neg y_{v,i,t}\lor\neg y_{v,i,t'})$ for every $v$, every $i$, and all $t<t'$.
    \item\label{enc:alo} \emph{At least one value per digit:}
        \begin{itemize}[label = --, leftmargin = 1.5em]
            \item $(\neg y_{v,i,0}\lor z_{v,i,0})$ and $(y_{v,i,0}\lor\neg z_{v,i,0})$, which express $z_{v,i,0}=y_{v,i,0}$;
            \item $(\neg z_{v,i,t-1}\lor z_{v,i,t})$, $(\neg y_{v,i,t}\lor z_{v,i,t})$, and $(z_{v,i,t-1}\lor y_{v,i,t}\lor\neg z_{v,i,t})$ for every $1\le t\le b-1$, which express $z_{v,i,t}=z_{v,i,t-1}\lor y_{v,i,t}$;
            \item $(z_{v,i,b-1})$, which express that some $y_{v,i,t}$ is true.
        \end{itemize}
    \item\label{enc:unused} \emph{Unused codes:} $(\neg y_{v,1,t_1}\lor\cdots\lor\neg y_{v,k,t_k})$ for every vertex $v$ and every digit string $(t_1,\ldots,t_k)$ that does not correspond to a label at $v$.
    \item\label{enc:pairs} \emph{Forbidden pairs:} $\bigl(\bigvee_{i\le k}\neg y_{u,i,t_i}\lor\bigvee_{i\le k}\neg y_{v,i,t'_i}\bigr)$ for every pair of labels at distinct vertices $u$ and $v$ that is forbidden by~\ref{c:heads} or~\ref{c:colors}, where $(t_1,\ldots,t_k)$ and $(t'_1,\ldots,t'_k)$ are the digit strings of the two labels.
\end{enumerate}

\noindent Now we prove that $\varphi$ correctly encodes valid choices of labels.

\begin{lemma}\label{lem:encoding}
    The satisfying assignments of $\varphi$ are in one-to-one correspondence with the valid choices of labels.
\end{lemma}
\begin{proof}
    If some vertex has no labels, then $\varphi$ is unsatisfiable and there is no valid choice, so assume that every vertex has at least one label.
    First, consider a satisfying assignment of $\varphi$, and fix a vertex $v$ and an index $i\in\{1,\ldots,k\}$.
    A straightforward induction on $t$ suffices to show that the clauses of type~\ref{enc:alo} force $z_{v,i,t}=y_{v,i,0}\lor\cdots\lor y_{v,i,t}$ for every $t$, and since $z_{v,i,b-1}$ is true, this implies that at least one $y_{v,i,t}$ is true.
    By~\ref{enc:amo}, exactly one of $y_{v,i,0},\ldots,y_{v,i,b-1}$ is true, say $y_{v,i,t_i}$.
    By~\ref{enc:unused}, the tuple $(t_1,\ldots,t_k)$ is the digit string of a label at $v$.
    Assigning this label to every vertex $v$ gives a choice of labels, and by~\ref{enc:pairs} it contains no pair forbidden by~\ref{c:heads} or~\ref{c:colors}, so it is valid.

    Conversely, consider a valid choice of labels.
    Set $y_{v,i,t}$ to true if and only if the $i$th digit of the label of $v$ is $t$, and set $z_{v,i,t}:=y_{v,i,0}\lor\cdots\lor y_{v,i,t}$.
    Then exactly one indicator variable of every digit is true, so all clauses of types~\ref{enc:amo} and~\ref{enc:alo} are satisfied.
    The clauses of type~\ref{enc:unused} are satisfied since every vertex receives the digit string of one of its labels, and those of type~\ref{enc:pairs} are satisfied since the choice is valid.
    Finally, observe that the two maps are inverse to each other, since in a satisfying assignment the auxiliary variables are completely determined by the indicator variables, which in turn are determined by the labels.
    Hence the correspondence is one-to-one.
\end{proof}

\noindent We are now ready to prove the main theorem of this section.

\begin{proof}[Proof of Theorem~\ref{thm:subgraph}]
    As described above, the algorithm picks the prime $p$, samples the non-negative integers corresponding to multiplicities, lists the labels at every vertex, and constructs the formula $\varphi$.
    By Lemmas~\ref{lem:count} and~\ref{lem:encoding}, for every choice of the multiplicities we have,
    \[
       \sat(\varphi)
       \ \ \equiv\ \ \sum_{C\in\mathcal{HC}(H)}\prod_{e\in C}w_e\pmod p.
    \]
    If $H$ has no Hamiltonian cycle, then the right-hand side is an empty sum, and hence $p$ divides $\sat(\varphi)$.
    If $H$ has a Hamiltonian cycle, then by Lemma~\ref{lem:survive}, $p$ does not divide $\sat(\varphi)$ with probability at least $(1-1/p)^n\ge2^{-2n/p}\ge2^{-2n/\log n}$, where the last step uses $p>\log n$.

    It remains to bound the size of $\varphi$ and the running time.
    The clauses of types~\ref{enc:amo}, \ref{enc:alo}, \ref{enc:unused}, and~\ref{enc:pairs} have width $2$, at most $3$, $k$, and $2k$, respectively, so $\varphi$ has width at most $2k=2\lceil(c+2)/\varepsilon\rceil$.
    To bound the number of variables, note that $k\le(c+3)/\varepsilon$ and $(c+2)/k\le\varepsilon$, and hence
    \[
        b
        \ \ \le\ \ 2D^{1/k}
        \ \ =\ \ 2(4C)^{1/k}s^{(c+2)/k}
        \ \ \le\ \ 8C\,s^{\varepsilon}
        \ \ \le\ \ 24C\log^{\varepsilon}n.
    \]
    Every vertex has $kb$ indicator variables and auxiliary variables, so $\varphi$ has $2knb\le48C(c+3)\,n\log^{\varepsilon}n/\varepsilon$ variables.
    Finally, $b\le2D^{1/k}$ gives $b^k\le2^kD$, so there are $kn\binom b2$ clauses of type~\ref{enc:amo}, $3knb$ clauses of type~\ref{enc:alo}, at most $2^knD$ clauses of type~\ref{enc:unused}, and at most $(nD)^2$ clauses of type~\ref{enc:pairs}.
    Since $k$ depends only on $c$ and $\varepsilon$, and $D=O(s^{c+2})=O(\log^{c+2}n)$, the formula $\varphi$ has length polynomial in $n$, and hence the algorithm runs in time polynomial in $n$.
    Finally, $s<p\le2s$ gives $\log n<p\le2\log n+4=O(\log n)$, which completes the proof of the theorem.
\end{proof}

\section{Discussion}\label{sec:proofs}

We have shown that {\sc Hamiltonian Cycle} and {\sc Hamiltonian Path} on $n$-vertex graphs reduce, in time $2^{O(n/\log n)}$, to counting modulo a small prime the satisfying assignments of CNF formulas of bounded width with $O(n\log^{\varepsilon}n)$ variables, and hence that both problems can be solved in subexponential time.
Our reduction is designed to be simple rather than optimal, and we conclude with two ways in which it can be strengthened. 
We are holding off posting these strengthening in order to write them in a human readable manner, and will do so in a future update.

First, the running time $n^{O(r)}$ of our sparsification comes from constructing the family $\F$ by brute force.
For fixed sets $X$ and $Y$ of size $r$, the ideas from the representative-family algorithms of~\cite{BCKN,FLPS} can be used to compute, in time $2^{O(r)}\ell^{O(1)}$, a family that contains the first completing connector of every routing for $(X,Y)$, and it then suffices to try only those sets $Z$ that are contained in one of these connectors.
Choosing $r=\Theta(n/(\log n\log\log n))$, this keeps the construction time at $2^{O(n/\log n)}\ell^{O(1)}$, and improves the maximum outdegree of the output graphs from $O(\log^4n)$ to $O((\log n\log\log n)^2)$, while ensuring that some output graph still contains a minimum-cost Hamiltonian cycle.

Second, assuming the Boolean tensor contraction bound in~\cite{OpenAIETH26}, one can count the Hamiltonian cycles of every sparse output graph exactly, and recover a Hamiltonian cycle from the first output graph with a positive count.
This gives a deterministic algorithm for {\sc Hamiltonian Cycle} with running time $2^{O(n\log\log n/\sqrt{\log n})}$, which extends to undirected graphs and to Hamiltonian paths, by the reductions described after Corollary~\ref{cor:algorithm}.

% Before submission, all authors should confirm the classifications and add
% any tools or contributions from work outside the drafting sessions described here.
\paragraph{AI Disclosure:} We use the categories proposed by the Simons Institute AI and TCS Working
Group~\cite{SimonsAITCS26}.

\begin{itemize}[leftmargin=1.5em]
    \item[--] Asking the research question: no.
    \item[--] Coming up with the approach: yes.
    \item[--] Proof development: yes.
    \item[--] Writing and exposition: yes.
    \item[--] Checking for bugs: yes.
    \item[--] Other supporting tasks: yes.
\end{itemize}

\noindent\textbf{Details.}
The result itself was obtained on November~21, 2026, with the help of ChatGPT Pro and Astra~6.2 with Ultra reasoning effort.
Since then, the authors have worked on simplifying the result: extracting the main ideas, simplifying them, and presenting them in a way that is accessible to human readers, again with the help of AI.
For writing, we have used Claude Opus~5.5 with high reasoning effort.
The authors of course take full responsibility for the contents of this paper.

\bibliographystyle{plainurl}
\bibliography{ref}

\end{document}